\documentclass{article}
\ifdefined\pdfsuppressptexinfo
  \pdftrailerid{}
\fi
\usepackage{strokeform-layout,times}

\usepackage{amsmath,amsfonts}

\usepackage{hyperref}

\usepackage{url}
\usepackage{amssymb}
\usepackage{booktabs}
\usepackage{xcolor}

\definecolor{crossrefcolor}{RGB}{0,0,0}
\hypersetup{colorlinks=true,linkcolor=crossrefcolor,citecolor=black,urlcolor=crossrefcolor}
\newcommand{\FigureRef}[2][]{\hyperref[#2]{Figure~\ref*{#2}#1}}
\newcommand{\FigRef}[2][]{\hyperref[#2]{Fig.~\ref*{#2}#1}}
\newcommand{\SectionRef}[1]{\hyperref[#1]{Section~\ref*{#1}}}
\newcommand{\TableRef}[2][]{\hyperref[#2]{Table~\ref*{#2}#1}}
\newcommand{\AppendixRef}[1]{\hyperref[#1]{Appendix~\ref*{#1}}}

\definecolor{StrokeFormNavy}{HTML}{294976}
\title{\raggedright
    \textbf{StrokeForm}: Semantic Co-Speech Gesture\\
    Generation with Kinematically Grounded\\
    Motion Tokens}

\usepackage{marvosym}
\author{%
    \hbox to \dimexpr\textwidth-2\tabcolsep\relax{%
        Jingchuan Hu\hfil
        Hongyun Yu\hfil
        Gaige Wang\hfil
        Jianchuan Chen\hfil
        Zhiwen Chen\textsuperscript{\normalfont\textdagger\,\Letter}\hfil
        Chengfei Lv\textsuperscript{\normalfont\textdagger}%
    }\\[1pt]
    \normalfont Taobao3D Team, Alibaba Group\\[1pt]
    \normalfont \textsuperscript{\textdagger}Project Leaders
    \quad \Letter\ Corresponding author%
    \\[1pt]
    \normalfont Project Page: {\hypersetup{urlcolor=StrokeFormNavy}\url{https://pixelai-team.github.io/TaoGesture}}%
}
\hypersetup{pdfauthor={Jingchuan Hu, Hongyun Yu, Gaige Wang, Jianchuan Chen, Zhiwen Chen, Chengfei Lv},
pdftitle={StrokeForm: Semantic Co-Speech Gesture Generation with Kinematically Grounded Motion Tokens}}

\usepackage{graphicx}
\usepackage{caption}

\begin{document}

\maketitle
\lhead{Published as a conference paper at ICLR 2027}
\raggedbottom
\vspace{-0.06in}

\begin{figure}[h!]
    \centering
    \setlength{\abovecaptionskip}{1pt}
    \includegraphics[width=0.98\linewidth]{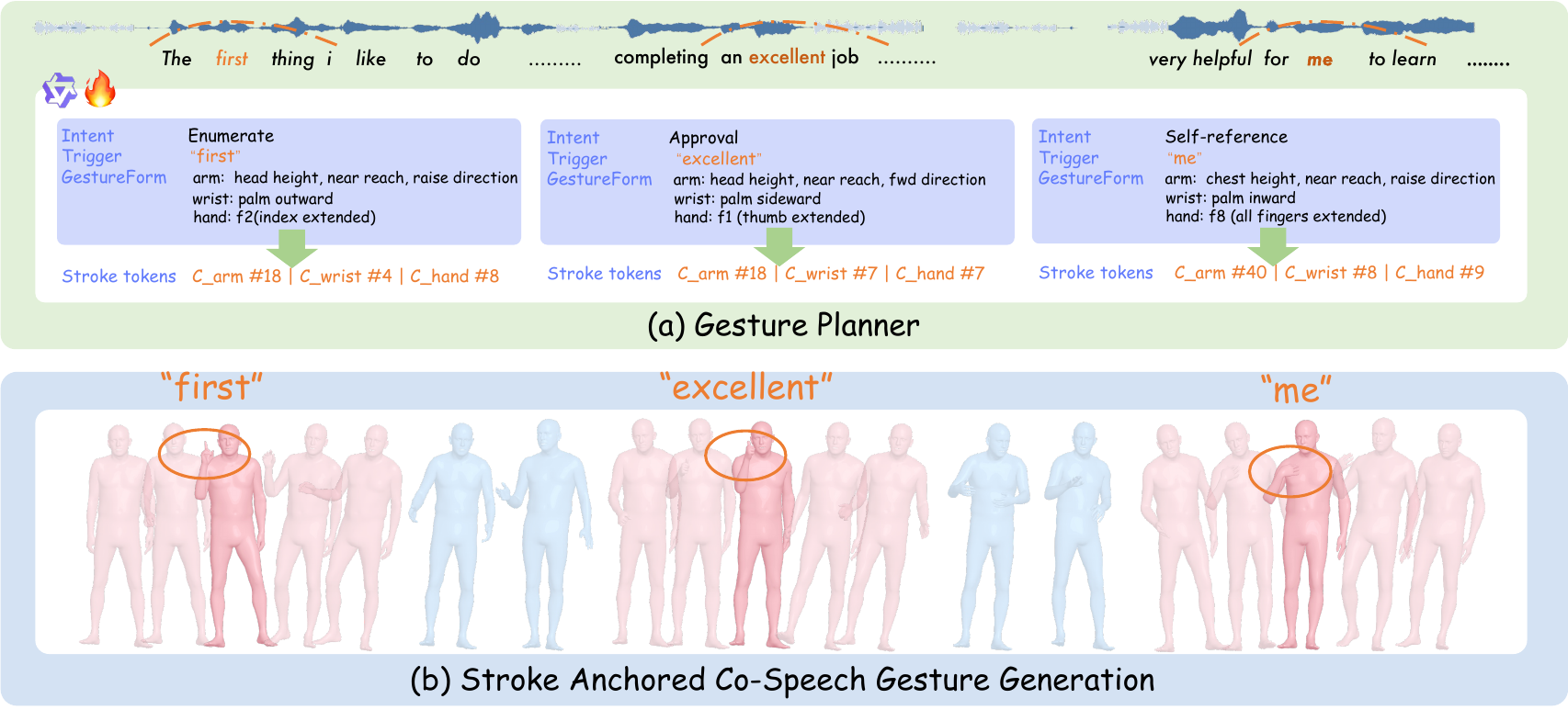}
    \caption{\textbf{StrokeForm.} (a) The Gesture Planner links a gesture form to a trigger span. A scheduler sets the stroke peak within that span. (b) Stroke tokens anchor the requested arm configuration, palm orientation, and handshape. Speech guides the motion around the peak. Orange circles mark selected gestures.}
    \label{fig:teaser}
\end{figure}

\begin{abstract}
Semantic co-speech gestures can take different forms even when they express the same meaning. For example, a speaker can indicate ``left'' with an extended index finger or an open hand. Generating either gesture requires coordinating the intended form with the relevant moment in speech.
We present StrokeForm, a framework that connects language-based gesture planning to motion generation through kinematically grounded motion tokens.
An adapted language model links a gesture form to a linguistic trigger, and a scheduler places the stroke peak within the trigger span. Users can also specify gesture events directly.
A grounded tokenizer maps supported arm configurations, palm orientations, and handshapes to fixed stroke-token addresses.
A speech-conditioned masked infiller preserves these anchors and generates the surrounding motion, while phase conditioning guides realization at the scheduled peak.
In a cross-method study on BEAT2, planner-guided StrokeForm-VQ achieves the highest mean semantic matching score among the evaluated generators.
With speech and timing held fixed, users can edit the requested gesture form and let StrokeForm regenerate the surrounding motion.
\end{abstract}

\section{Introduction}
\label{sec:introduction}

Co-speech gesture generation aims to synthesize body and
hand movements that naturally accompany speech.
Recent methods have improved motion realism, rhythmic
synchrony, and holistic body--hand coordination
\citep{liu2024emage,qi2025co3gesture,liu2025gesturelsm}.
However, natural movement does not necessarily convey
the meaning of an utterance.
Human evaluations show that motion naturalness and
appropriateness for the accompanying speech can diverge
substantially \citep{nagy2025reliable}.
This distinction is particularly important for semantic
co-speech gestures, whose communicative role depends
on their relation to linguistic content.

Semantic gestures convey meaning through body and hand
movements coordinated with speech
\citep{mcneill1992hand,kendon2004gesture}.
In \FigRef{fig:teaser}, an extended index finger expresses enumeration near
``first,'' while a body-directed hand configuration may
express self-reference near ``me.''
Generating such expressions requires interpreting
linguistic context and realizing an appropriate gesture
at the relevant moment.
Neither step has a unique solution.
An utterance may admit several gesture expressions,
and each expression can be realized through different
joint configurations and trajectories.
We focus on gestures with salient arm or hand
configurations around a single stroke peak, allowing
the requested configuration to be specified without
prescribing the complete movement.

Existing methods introduce semantic guidance through
linguistic representations, communicative intents,
or retrieved motion examples
\citep{zhang2024semanticgesticulator,zhang2025semtalk,
mughal2025raggesture,liu2025intentionalgesture,
suresh2026semanticmotionanchors}.
We specify measurable kinematic attributes at linguistic anchors while
leaving the rest of the trajectory open.

We present StrokeForm, connecting planning and generation through
kinematically grounded stroke tokens.
An adapted language model proposes linguistic triggers and
gesture forms. Users can also specify events directly.
A grounded tokenizer maps supported specifications to fixed
stroke-token addresses while learning their motion realizations.
A speech-conditioned masked infiller completes surrounding motion,
while separate phase conditions guide realization at scheduled
stroke peaks.
For example, a speaker can indicate ``left'' with an index finger
or an open hand. We can change this request while keeping speech and timing fixed.

On BEAT2~\citep{liu2024emage}, StrokeForm-VQ achieves a higher mean
semantic matching score with planning than with audio alone. In a separate
test, editing the form request increases agreement with the edited target.

Our contributions are summarized as follows.
\begin{itemize}
    \item \textbf{Stroke-peak event formulation.}
    We formulate a class of semantic co-speech gestures as
    stroke-peak-centered events, linking measurable form specifications
    to linguistic triggers while leaving surrounding motion generative.

    \item \textbf{Kinematically grounded motion tokens.}
    We introduce a tokenizer compiling supported specifications
    into fixed, partwise stroke-token addresses, plus a
    stroke-anchored masked infiller and phase-conditioned decoder
    for gesture-event realization.

    \item \textbf{Language-guided gesture realization.}
    We connect language-guided planning to the grounded motion interface
    and evaluate semantic matching, form execution, and responsiveness to edits
    in separate controlled comparisons.
\end{itemize}

\section{Related Work}
\label{sec:related}

\paragraph{Semantic co-speech gesture generation.}
Speech-driven gesture generation has advanced motion realism,
rhythmic synchrony, and holistic body--hand
coordination~\citep{liu2024emage,liu2025gesturelsm,qi2025co3gesture,cheng2025hologest,zhang2026globaldiff}.
Text-aware approaches incorporate linguistic context through
learned representations, token priors, or frame-level semantic
emphasis~\citep{liu2025contextualgesture,zhang2025semtalk,liu2025semges,liu2026semconflow}.
Other methods introduce explicit semantic guidance through
motion retrieval~\citep{mughal2025raggesture,cheng2024siggesture,yang2025gesturehydra},
semantic categories or communicative
intents~\citep{zhang2024semanticgesticulator,liu2025intentionalgesture},
and natural-language descriptions paired with motion
examples~\citep{suresh2026semanticmotionanchors,chen2025meco}.
StrokeForm specifies measurable attributes at linguistic anchors.
We evaluate their execution geometrically and their semantic appropriateness
through human judgments.

\paragraph{Motion representations and controllable generation.}
Discrete motion tokenizers support generative modeling through
part-wise and residual vector
quantization~\citep{liu2024emage,guo2024momask,nagano2026dyaplex}.
Recent work further explores diffusion-decoded and
language-guided codebooks~\citep{gu2026motok,yan2026lgtok},
discrete--continuous factorization~\citep{wang2026dcmotion},
and codebook regions associated with semantic
categories~\citep{zhao2026personagest}.
Complementary approaches incorporate explicit motion constraints,
including keyframes and spatial targets, through masked token
modeling~\citep{pinyoanuntapong2024mmm,pinyoanuntapong2025maskcontrol},
diffusion-based control~\citep{dai2024motionlcm,zhao2025dartcontrol},
and sparse-keyframe interpolation~\citep{zhan2026umo}.
We ground fixed token addresses in measurable attributes while learning
their motion realizations. Iterative masked generation~\citep{chang2022maskgit,guo2024momask}
preserves these anchors and completes the surrounding motion.

\section{Method}
\begin{figure}[!ht]
    \centering
    \includegraphics[width=\linewidth]{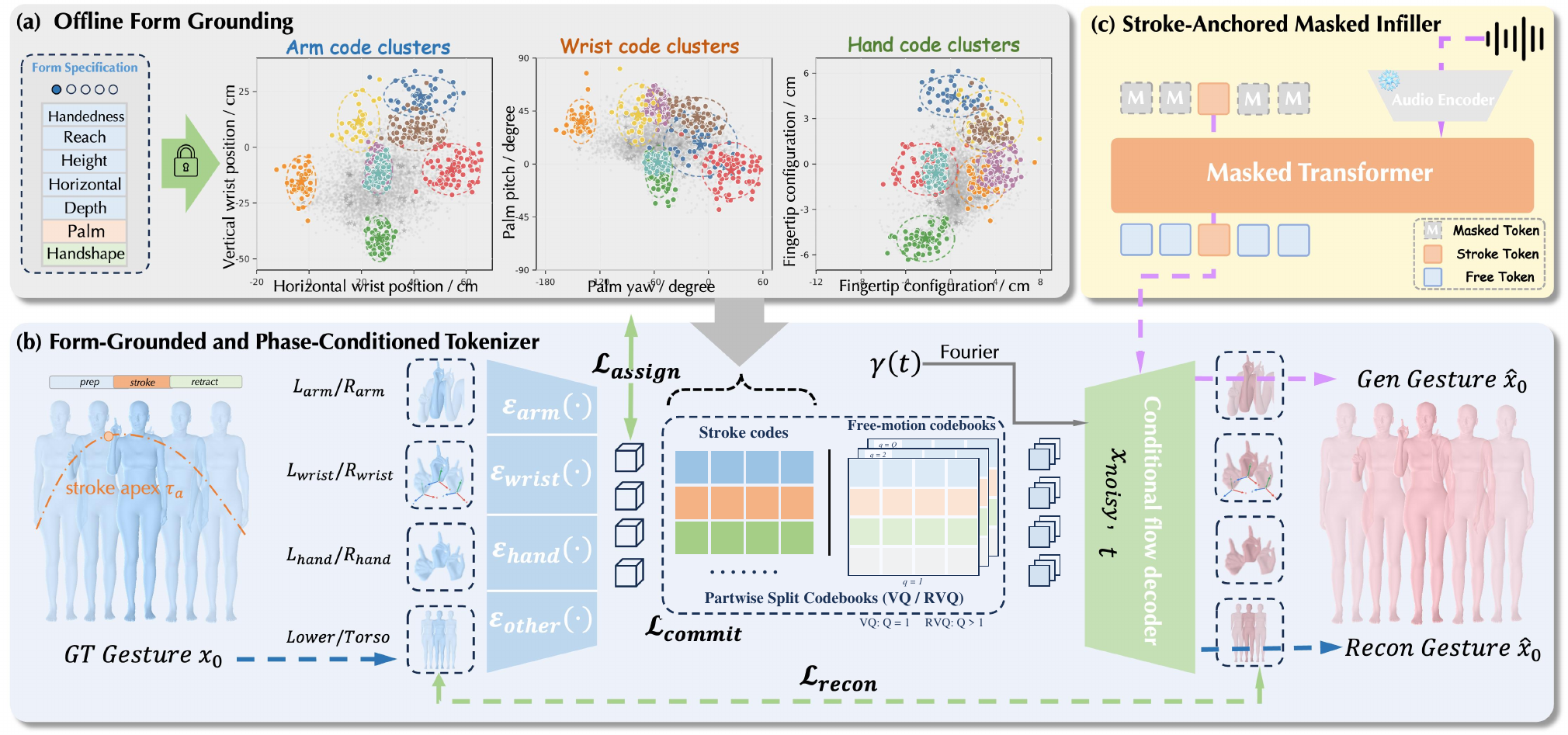}
    \caption{\textbf{StrokeForm architecture.} (a) Offline grounding assigns fixed addresses to
    supported arm, wrist, and hand keys. (b) Partwise encoders use separate stroke and
    free-motion codes. Stacked sheets indicate residual levels in RVQ. A phase-conditioned flow
    decoder learns to realize the requested attributes at the peak. (c) The masked infiller
    preserves anchors and predicts surrounding tokens from speech for the shared decoder.}
    \label{fig:overview}
\end{figure}

We link a gesture form to a linguistic trigger through a timed event
(\SectionRef{sec:events}). The tokenizer maps supported forms to stroke
tokens (\SectionRef{sec:tokenizer}). The infiller preserves these anchors and
generates surrounding motion from speech (\SectionRef{sec:infiller}).
The Gesture Planner proposes forms and triggers (\SectionRef{sec:planner}).
\FigureRef{fig:overview} shows how the motion modules use the resulting events.

\subsection{Gesture Events and Form Specifications}
\label{sec:events}

\paragraph{Gesture events.}
We link each gesture to a linguistic span and a motion interval. For
example, an extended index finger can mark enumeration near ``first,''
while a hand directed toward the speaker can mark self-reference near ``me.''

The stroke is the principal meaning-bearing phase of a gesture~\citep{mcneill1992hand}.
For gestures with a salient arm or hand configuration, we use the stroke
peak as the reference time for realizing the requested form. An event is
\begin{equation}
    E_m = (\ell_m, h_m, \kappa_m, \mathbf{t}_m),
    \qquad
    \mathbf{t}_m = (t_{0,m}, t_{a,m}, t_{1,m}),
    \label{eq:event}
\end{equation}
where $\ell_m$ is the linguistic trigger span,
$h_m \in \{\mathrm{left}, \mathrm{right}, \mathrm{both}\}$
identifies participating hands, and $\kappa_m$ is the
form specification.
The timestamps $t_{0,m} < t_{a,m} < t_{1,m}$ denote
event onset, stroke peak, and offset.
The gesture can extend beyond its trigger span. We specify attributes at
one shared peak and generate the surrounding motion (\FigRef[(b,c)]{fig:overview}).
Expressions that rely on extended trajectories, multiple strokes, or
asynchronous bimanual phases fall outside this formulation.

\paragraph{Form specifications.}
Arm configuration describes body-relative placement, reach, elbow flexion,
and inter-hand relations. Palm orientation describes facing direction,
and handshape describes finger configuration. Together these cues specify
the requested form while leaving the exact pose and trajectory open.

The schema has nine field types and 67 field-specific values. For participating side $s$,
\begin{equation}
    \kappa_m^s = (\kappa_{m,1}^s,\ldots,\kappa_{m,9}^s)
    \in \prod_{j=1}^{9}
    \bigl(\mathcal{V}_j \cup \{\varnothing\}\bigr),
    \qquad
    \sum_{j=1}^{9} |\mathcal{V}_j| = 67,
    \label{eq:form_spec}
\end{equation}
where $\mathcal{V}_j$ is field type $j$'s value set and
$\varnothing$ denotes an inactive or unavailable attribute.
The event specification $\kappa_m$ collects the participating
side specifications, which share handedness $h_m$ and the
bimanual relation.
For motion-derived labels, the seven per-side geometric fields satisfy
\begin{equation}
    \kappa_{m,j}^{s}
    =
    Q_j\!\left(r_j^{s}(\mathbf{x},t_{a,m})\right),
    \qquad j\in\mathcal{J}_{\mathrm{geom}},
    \label{eq:form_readout}
\end{equation}
where $\mathcal{J}_{\mathrm{geom}}$ indexes the seven fields.
Each $Q_j$ discretizes a forward-kinematic readout $r_j^s$.
Training support and a pilot decoder's resolution guide the binning of
continuous attributes. Finger geometry defines handshape categories.
We freeze the schema before learning the tokenizer or adapting the planner.
The resulting labels supervise the planner and define the partwise keys
in \FigRef[(a)]{fig:overview} (\AppendixRef{app:tokenizer-implementation}).

\subsection{Kinematically Grounded Motion Tokenizer}
\label{sec:tokenizer}

The tokenizer lets us request a form without selecting a complete motion.
We give each supported combination of attributes a fixed, partwise
stroke-token address. The infiller preserves these addresses while
the decoder learns a distribution of realizations for each form.
We describe single-level VQ below. Six-level RVQ uses the same
addresses (\AppendixRef{app:tokenizer-implementation}).

\paragraph{Grounding specifications to stroke tokens.}
We divide SMPL-X motion~\citep{pavlakos2019smplx} into eight partitions
covering the left and right arms, wrists, and hands, the trunk, and the lower body.
Each encoder produces
$\mathbf{z}_p=E_p(\mathbf{x}_p)$ at one quarter of the frame rate.
Arm, wrist, and hand partitions each have disjoint stroke and free-motion codebooks
$\mathcal C_p=[\mathcal C_{\mathrm{stroke},p}\mid\mathcal C_{\mathrm{free},p}]$.
The trunk and lower body use only free-motion codes.

For each controllable partition, we group training readouts by form key
to build a vocabulary $\mathcal K_p$. Before training, we fix a mapping $g_p$ from each supported key to a unique address (\FigRef[(a)]{fig:overview}). The embeddings and their realizations remain learned.
Each address specifies a form class (\FigRef[(a)]{fig:grounding}).

\suppressfloats[t]
\begin{figure}[t]
    \centering
    \includegraphics[width=\linewidth]{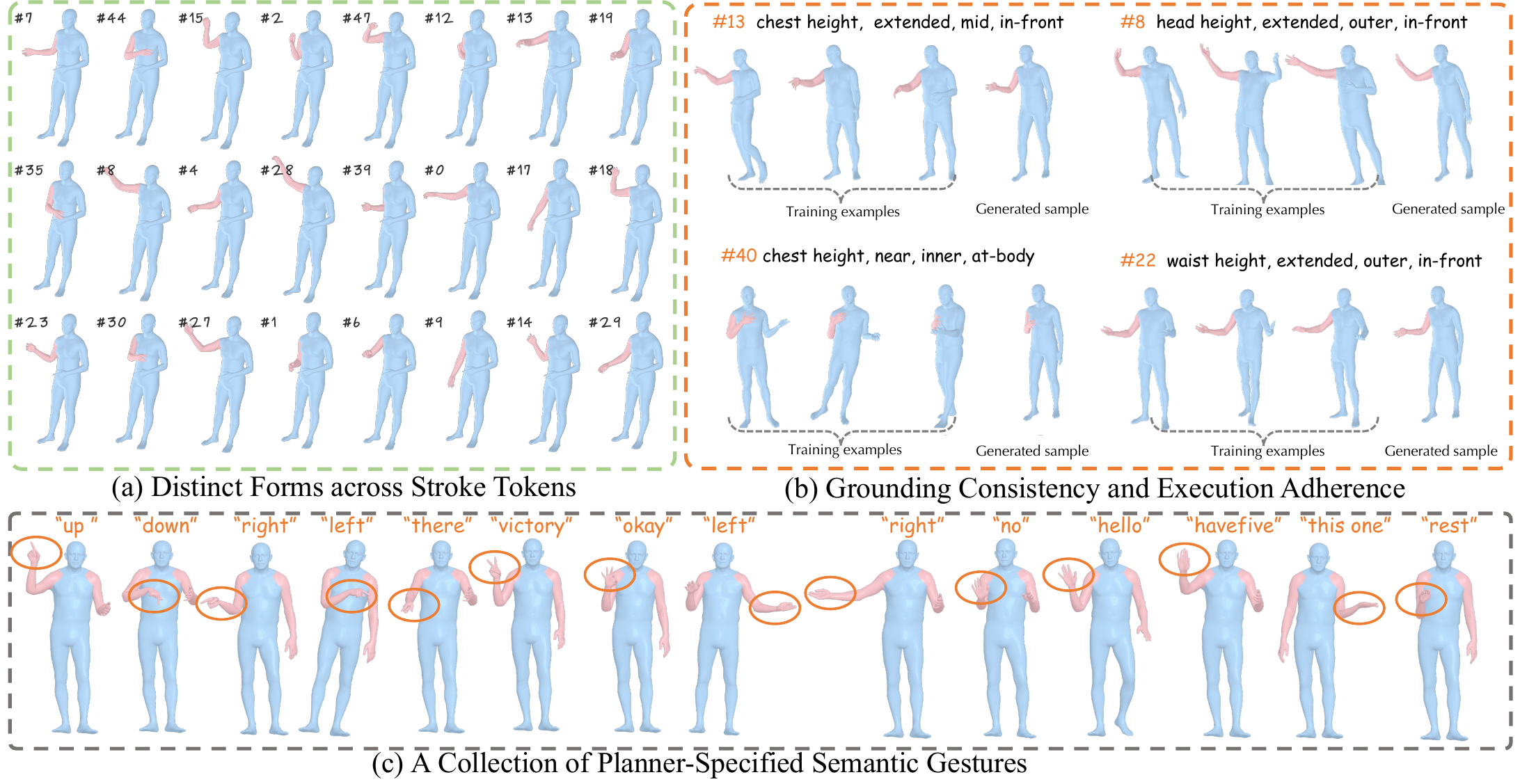}
    \caption{\textbf{Kinematic grounding.} (a) 24 of 48 right-arm stroke codes on a fixed body.
    (b) For each of four codes, three BEAT2 examples and a generated pose share
    the specified attributes. (c) Gestures generated from planner requests. Pink marks
    the controlled arm or arms.}
    \label{fig:grounding}
\end{figure}

Let $\mathcal P_m$ contain the participating arm, wrist, and hand partitions.
We retain an event only if each required key is complete and
$\kappa_{m,p}\in\mathcal K_p$ for every $p\in\mathcal P_m$.
With $n_{a,m}$ denoting the token position that contains the peak, we set
\begin{equation}
    q_{n,p} =
    \begin{cases}
        g_p(\kappa_{m,p}),
        & n=n_{a,m},\ p\in\mathcal{P}_m,\\
        \operatorname{NN}_{\mathcal{C}_{\mathrm{free},p}}
        \bigl(\mathbf{z}_{n,p}\bigr),
        & \text{otherwise},
    \end{cases}
    \label{eq:grounded_quantization}
\end{equation}
where $\mathbf{z}_{n,p}$ is the encoder latent at
position $n$ for partition $p$, and
$\operatorname{NN}$ returns the nearest free-code index.
Rejected events remain in training as free motion. We concatenate
embeddings across partitions and decode them jointly (\FigRef[(b)]{fig:overview}).

\paragraph{Phase-conditioned decoding.}
Each token spans four frames, so its position alone cannot
distinguish different peak times within the same token. We
normalize signed progress $\tau_t$ relative to $t_{a,m}$ by the pre- or
post-peak duration and preserve absolute timing with
$\delta_t=(t-t_{a,m})/s_{\mathrm{time}}$ for fixed $s_{\mathrm{time}}$.
The frame-level condition is
\begin{equation}
    \gamma_t
    =
    \operatorname{PhaseEnc}
    \bigl(\tau_t,\delta_t,e_t\bigr),
    \label{eq:phase_condition}
\end{equation}
where $e_t$ indicates event membership. Frames outside retained events
receive a null condition. We repeat token embeddings to obtain $\mathbf z_{\mathrm{frame}}$ and use a
flow-matching decoder to predict clean SMPL-X rotations,
\begin{equation}
    \hat{\mathbf{x}}
    =
    D\bigl(
        \mathbf{z}_{\mathrm{frame}},
        \gamma,
        \mathbf{x}_{\mathrm{noisy}},
        u
    \bigr),
    \label{eq:motion_decoder}
\end{equation}
where $\mathbf{x}_{\mathrm{noisy}}$ is the interpolated noise--motion
input and $u$ flow time.
Phase conditioning modulates decoder blocks through FiLM;
inference integrates the flow from noise.

\paragraph{Learning attribute execution.}
In \FigRef[(b)]{fig:grounding}, right-arm code~40 places the hand near
the chest in three recorded examples and a generated pose. The joint angles
can vary while these attributes are preserved.
Assignment supervision aligns encoder latents with prescribed
stroke codes, whose embeddings are updated toward assigned latents.
Anchors use embeddings addressed by $g_p$.
We supervise stroke-peak attributes on the decoder's clean-motion estimate,
\begin{equation}
    \mathcal{L}_{\mathrm{exec}}
    =
    \frac{1}{|\mathcal{I}|}
    \sum_{(m,s,j)\in\mathcal{I}}
    w(u)
    \frac{
        d_j\!\left(
            r_j^{s}(\hat{\mathbf{x}},t_{a,m}),
            \Omega_j(\kappa_{m,j}^{s})
        \right)
    }{s_j},
    \label{eq:execution_loss}
\end{equation}
where $\mathcal I$ indexes events, sides, and requested geometric fields.
For the readout in Eq.~(\ref{eq:form_readout}), $d_j$ vanishes in the target
region $\Omega_j$ and penalizes deviations outside it, normalized by $s_j$.
The weight $w(u)$ emphasizes low flow times. The loss vanishes for empty
$\mathcal I$. Differentiable forward kinematics evaluates all fields on
one decoded peak frame. \AppendixRef{app:tokenizer-implementation} gives
the full objective, including temporal and elbow losses.

For audio-only generation we also train with free codes, null phase, and
no assignment or execution loss. We freeze the encoders, codebooks, and
decoder before training the infiller.

\subsection{Stroke-Anchored Token Infilling}
\label{sec:infiller}

Following MoMask~\citep{guo2024momask}, we preserve the stroke anchors
$\mathcal A$ and predict base-level tokens at the remaining positions
$\mathcal F$ from free-motion codebooks (\FigRef[(c)]{fig:overview}).
A shared transformer with partition-specific heads uses visible tokens,
speech features pooled to token rate, and token-level phase $\phi$ relative
to scheduled peaks. The decoder receives frame-level phase $\gamma$.

\paragraph{Masked training.}
Given targets $\mathbf{q}^{\star}$ from the frozen tokenizer,
we mask a nonempty subset $\mathcal{M}\subseteq\mathcal{F}$
while keeping anchors visible:
\begin{equation}
    \mathcal{L}_{\mathrm{infill}}
    =
    -\frac{1}{|\mathcal{M}|}
    \sum_{(n,p)\in\mathcal{M}}
    \log P_{\theta}
    \left(
        q^\star_{n,p}
        \mid\tilde{\mathbf{q}},\phi,\mathrm{speech}
    \right),
    \label{eq:infill_loss}
\end{equation}
where $\tilde{\mathbf{q}}$ contains anchors, visible free tokens,
and masks; anchors are never prediction targets.
Anchor-free training uses $\mathcal{A}=\varnothing$ and
null phase conditioning to support audio-only generation.

\paragraph{Anchor-centric generation.}
Starting with all free positions masked, each round predicts
masked tokens and retains a scheduled fraction ranked by
\begin{equation}
    R_{n,p}
    =
    w_{\mathrm{phase}}R_{\mathrm{phase},n}
    +
    w_{\mathrm{conf}}R_{\mathrm{conf},n,p},
    \label{eq:retention_score}
\end{equation}
where $R_{\mathrm{phase},n}$ decreases with distance to a
stroke peak and $R_{\mathrm{conf},n,p}$ measures prediction
confidence.
We remask low-scoring predictions to favor completion near anchors.
Within a round we update arms, wrists, then hands, keeping anchors fixed.
Without events we rank by confidence alone. The RVQ variant predicts
residual levels before decoding under $\gamma$ (\AppendixRef{app:implementation}).
To edit a form, we replace its anchors and regenerate free motion with
speech and timing unchanged.

\subsection{Gesture Planner}
\label{sec:planner}

\begin{figure}[!ht]
    \centering
    \includegraphics[width=\linewidth]{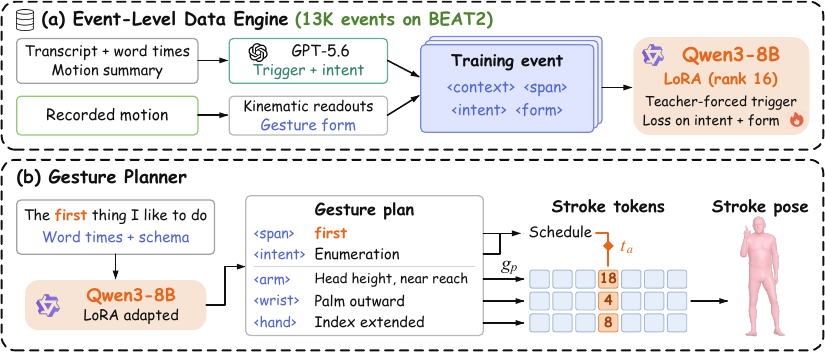}
    \caption{\textbf{Gesture Planner.}
    (a) Training pairs linguistic labels with measured forms. (b) For ``first'' in \FigRef{fig:teaser}, the scheduler sets the peak and $g_p$ assigns three anchors. Speech guides infilling in blue.}
    \label{fig:planner-pipeline}
\end{figure}

\paragraph{Supervision and adaptation.}
We pair 13,216 training events with their linguistic contexts
(\FigRef[(a)]{fig:planner-pipeline}). GPT-5.6 proposes triggers and intents.
We review a sample of these annotations. We derive form labels from
recorded motion using the readouts in \SectionRef{sec:events}. Unannotated intervals may also contain gestures.

We adapt Qwen3-8B~\citep{yang2025qwen3technicalreport} with LoRA~\citep{hu2022lora}.
We serialize the trigger, intent, and form. With teacher-forced triggers,
we supervise only the intent and form tokens:
\begin{equation}
    \mathcal{L}_{\mathrm{adapt}}
    =
    -\mathbb{E}_{(c,y)}
    \sum_{k\in\mathcal{S}_{\mathrm{IF}}(y)}
    \log p_{\theta,\Delta}(y_k\mid c,y_{<k}),
    \label{eq:planner_adaptation}
\end{equation}
where $c$ is the context, $y$ the serialized event, $\theta$ the frozen
parameters, $\Delta$ the LoRA parameters, and $\mathcal S_{\mathrm{IF}}$
the intent and form positions. We prompt for triggers at inference without
directly supervising their selection during adaptation.

\paragraph{Prediction and compilation.}
Given a transcript, word timestamps, and the schema, constrained decoding
produces a sparse, possibly empty event list in one pass.
For ``first'' in \FigRef[(b)]{fig:planner-pipeline}, the arm, wrist, and
hand addresses are 18, 4, and 8. The scheduler determines where to place them.
For a trigger span $[s_0,s_1]$, we schedule the peak at
$t_a=s_0+\rho_{\mathrm{intent}}(s_1-s_0)$.
We use the median relative peak position for that intent in training,
clipped to $[0.2,0.8]$, as $\rho_{\mathrm{intent}}$. Median pre- and
post-peak durations for that intent determine $t_0$ and $t_1$.

We require $t_0<t_a<t_1$ after grid projection and complete, supported keys
for every participating partition. User requests bypass the confidence check applied to planner outputs. Processing events in peak order, we reject overlaps and occupied
anchor positions. Accepted events set $q_{n_{a,m},p}=g_p(\kappa_{m,p})$ for
$p\in\mathcal P_m$ and supply $\phi$ and $\gamma$. Rejected events supply
neither. If none remain, generation proceeds in audio-only mode.

\section{EXPERIMENTS}
\subsection{Settings}
\label{sec:setup}

\definecolor{bestcolor}{RGB}{170,35,45}
\definecolor{secondcolor}{RGB}{25,85,165}
\newcommand{\bestresult}[1]{\textcolor{bestcolor}{\textbf{#1}}}
\newcommand{\secondresult}[1]{\textcolor{secondcolor}{#1}}

\paragraph{Dataset and implementation.}
We follow the official BEAT2 English clip-level split~\citep{liu2024emage}, using
\texttt{train+additional} for training, \texttt{val} for model
selection, and \texttt{test} for evaluation.
Filtering for annotated gesture events and available features
yields 1,144/92/225 clips (43.8/1.9/4.4 hours).
The 25 speakers overlap across splits, so evaluation concerns
held-out clips rather than unseen-speaker generalization.
We represent 52 SMPL-X joints by 6D rotations at 30 fps and
encode 120 frames into 30 token positions. Each module trains on one NVIDIA H20
(\AppendixRef{app:implementation}).

\paragraph{Generation evaluation.}
We compare two generation modes. In audio-only mode the infiller
predicts free-motion tokens from speech. In LLM-plan mode it also receives
events compiled from the adapted planner's predictions.
We report Fr\'echet Gesture Distance (FGD), beat consistency (BC), and
motion diversity (DIV). Following GENEA~\citep{nagy2026geneachallenge2026largescale},
we evaluate realism with silent pairwise comparisons and speech alignment by
matching motion to audio. For semantic appropriateness, viewers match muted
motion to one of two sentences on 20 segments containing semantic events.
After quality control, 108 participants contributed realism judgments and 72
contributed to each matching task (\AppendixRef{app:human-evaluation}).

\subsection{Results}
\label{sec:results}

\begin{table}[!ht]
\centering\small
\setlength{\tabcolsep}{3.5pt}
\caption{\textbf{Quantitative comparison on BEAT2.}
Lower FGD and smaller absolute deviations from ground truth (GT) for BC and DIV
are better. \bestresult{Red} and \secondresult{blue} rank the top two generated
results for each motion metric. RAG-Gesture motion metrics come from its paper.
Sem.\ and Speech give mean matching scores in $[-1,1]$. Elo measures realism
with GT fixed at 1000. The cross-method human study in \FigRef{fig:human_eval} compares
the two VQ modes with four baselines and GT.}

\label{tab:main}
\resizebox{\textwidth}{!}{\begin{tabular}{l*{9}{r}}
\toprule
&\multicolumn{3}{c}{Single speaker}&\multicolumn{3}{c}{All 25 speakers}&\multicolumn{3}{c}{Human evaluation}\\
\cmidrule(lr){2-4}\cmidrule(lr){5-7}\cmidrule(lr){8-10}
Method / mode&FGD $\downarrow$&BC $\rightarrow$&DIV $\rightarrow$&FGD $\downarrow$&BC $\rightarrow$&DIV $\rightarrow$&Sem. $\uparrow$&Speech $\uparrow$&Elo $\uparrow$\\
\midrule
Ground truth&--&0.703&11.97&--&0.477&7.29&0.41&0.45&1000\\
EMAGE~\citep{liu2024emage}&0.551&0.772&13.06&0.692&0.284&6.06&-0.05&0.05&934\\
SemTalk~\citep{zhang2025semtalk}&0.428&0.777&12.91&\secondresult{0.356}&0.841&8.41&0.23&0.07&942\\
EchoMask~\citep{zhang2025echomask}&0.462&0.774&13.37&0.566&\bestresult{0.495}&9.30&-0.04&-0.10&935\\
RAG-Gesture~\citep{mughal2025raggesture}&0.808&0.734&\bestresult{11.97}&0.487&0.514&9.94&0.04&-0.09&947\\
StrokeForm-VQ / audio-only&0.497&0.736&13.18&0.421&0.784&9.23&0.25&0.16&967\\
StrokeForm-VQ / LLM-plan&0.604&0.798&12.68&0.588&0.828&8.26&0.40&0.25&934\\
\midrule
StrokeForm-RVQ / audio-only&\bestresult{0.378}&\secondresult{0.727}&\secondresult{12.48}&\bestresult{0.348}&0.508&\bestresult{7.74}&--&--&--\\
StrokeForm-RVQ / LLM-plan&\secondresult{0.425}&\bestresult{0.722}&12.66&0.416&\secondresult{0.498}&\secondresult{7.96}&--&--&--\\

\bottomrule
\end{tabular}}
\end{table}

\begin{figure}[!ht]
    \centering
    \includegraphics[width=\textwidth]{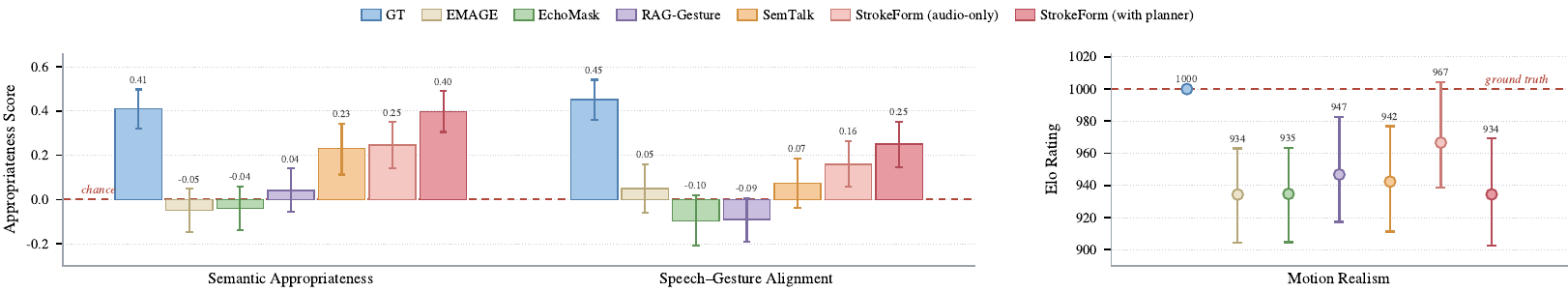}
\caption{\textbf{Cross-method human evaluation on BEAT2.}
    Error bars show participant-bootstrap 95\% confidence intervals.
    Zero on either matching task indicates no net preference for the matched alternative.}

    \label{fig:human_eval}
\end{figure}

\paragraph{Quantitative results.}
In the cross-method study (\TableRef{tab:main}, \FigRef{fig:human_eval}),
planning raises StrokeForm-VQ's semantic score from 0.25 to 0.40 and its
speech alignment score from 0.16 to 0.25, the highest means among the generators.
The realism difference is $-33$ Elo (95\% CI $[-71,+9]$).
Planning brings DIV closer to GT but increases FGD and the BC deviation.

\paragraph{Motion representation.}
RVQ reduces audio-only FGD to 0.378 for one speaker and 0.348 for all 25.
With planner conditioning, the 25-speaker FGD increases from 0.348 to 0.416.

\begin{table*}[t]

\begin{minipage}[t]{0.45\textwidth}
\normalcolor
\caption{\textbf{VQ form execution (\%).}
Targets are $\kappa$ above and $\kappa'$ below.}
\label{tab:execution}

    \centering
    \small
    \setlength{\tabcolsep}{2.5pt}
    \renewcommand{\arraystretch}{1.0}

    \begin{tabular}{@{}lrrrr@{}}
        \toprule
        & \multicolumn{3}{c}{Slot agreement $\uparrow$}
        & Event \\
        \cmidrule(lr){2-4}
        Request
        & Arm & Wrist & Hand & success $\uparrow$ \\
        \midrule
        Audio-only
        & 30.7 & 38.4 & 42.9 & 3.1 \\
        Prior-sampled
        & 33.1 & 41.2 & 45.7 & 3.8 \\
        Reference $\kappa$
        & \textbf{79.8} & \textbf{85.1}
        & \textbf{86.9} & \textbf{44.2} \\
        \midrule
        Original $\kappa$
        & 22.6 & 29.4 & 32.1 & 1.2 \\
        Edited $\kappa'$
        & \textbf{71.6} & \textbf{77.9}
        & \textbf{80.8} & \textbf{33.8} \\
        \bottomrule
    \end{tabular}

\end{minipage}\hfill
\begin{minipage}[t]{0.505\textwidth}

\centering\small\setlength{\tabcolsep}{2pt}
\caption{\textbf{Form control ratings.} Following and naturalness use 1--5 ratings.}

\label{tab:control-human}
\renewcommand{\arraystretch}{1.22}
\begin{tabular}{@{}lrrr@{}}\toprule
Method&Follow. $\uparrow$&Edit (\%) $\uparrow$&Natural. $\uparrow$\\\midrule
Semantic Gesticulator&3.4&45&2.6\\
RAG-Gesture&2.7&23&3.4\\
StrokeForm-RVQ&\textbf{4.6}&\textbf{88}&\textbf{4.2}\\\bottomrule
\end{tabular}

\end{minipage}
\end{table*}

\begin{figure}[ht]
\centering
\includegraphics[width=\linewidth]{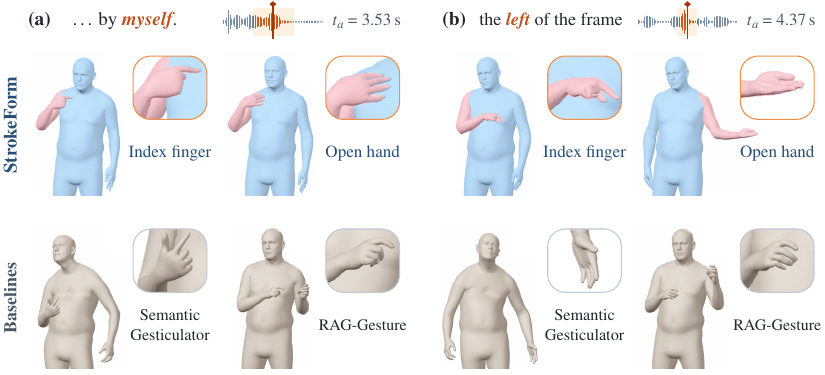}
\caption{\textbf{Two forms for the same intent.} Each panel compares poses at the same requested peak $t_a$ (diamond) within the trigger span (orange). Pink marks the controlled arm. (a) For ``myself,'' the right hand changes shape. (b) For ``left'' (speaker's left), the active arm also changes.}
\label{fig:form-control-comparison}
\end{figure}

\paragraph{Form execution.}
We hold speech and timing fixed and supply motion-derived requests independently
of the planner. Of 3,599 annotated test events, 68\% pass compilation.
Rare combinations of attributes account for most exclusions. On this subset,
we measure agreement per attribute and count joint success only if all seven
geometric fields on every requested side match at the requested frame.
Handedness and bimanual relation guide addressing and are excluded from this score.

\paragraph{Executing a reference form.}
With a reference request, StrokeForm-VQ achieves 44.2\% joint success,
compared with 3.1\% for audio-only and 3.8\% for prior-sampled requests
(\TableRef{tab:execution}). Agreement reaches 79.8\% for the arm, 85.1\%
for the wrist, and 86.9\% for the hand. Requiring all attributes at the same
frame is substantially harder than satisfying them individually.
With RVQ, reference-conditioned joint success is 45.4\%.

\paragraph{Changing the request.}
We keep the utterance and the event schedule fixed, replace the
requested stroke tokens, and regenerate the surrounding free motion.
To isolate the effect of the edit, we score both the original
and edited outputs against the \emph{same edited target} $\kappa'$.
Changing the request from $\kappa$ to $\kappa'$ raises joint success
from 1.2\% to 33.8\%.

\paragraph{Human judgments of edits.}
Across 12 events and four intents, 20 participants judged whether
each edit achieved the requested change and preserved the specified attributes
(\FigRef{fig:form-control-comparison}). StrokeForm-RVQ achieved 88\% successful judgments,
compared with 45\% for Semantic Gesticulator and 23\% for RAG-Gesture
using their native controls (\TableRef{tab:control-human}).
Each rate uses 120 binary judgments per method
(\AppendixRef{app:control-human}). Viewers compare pairs of videos, while the geometric test in
\TableRef{tab:execution} scores all specified fields at a single frame.

\begin{figure*}[t]
    \centering
    \setlength{\abovecaptionskip}{2pt}
    \includegraphics[width=0.97\linewidth]{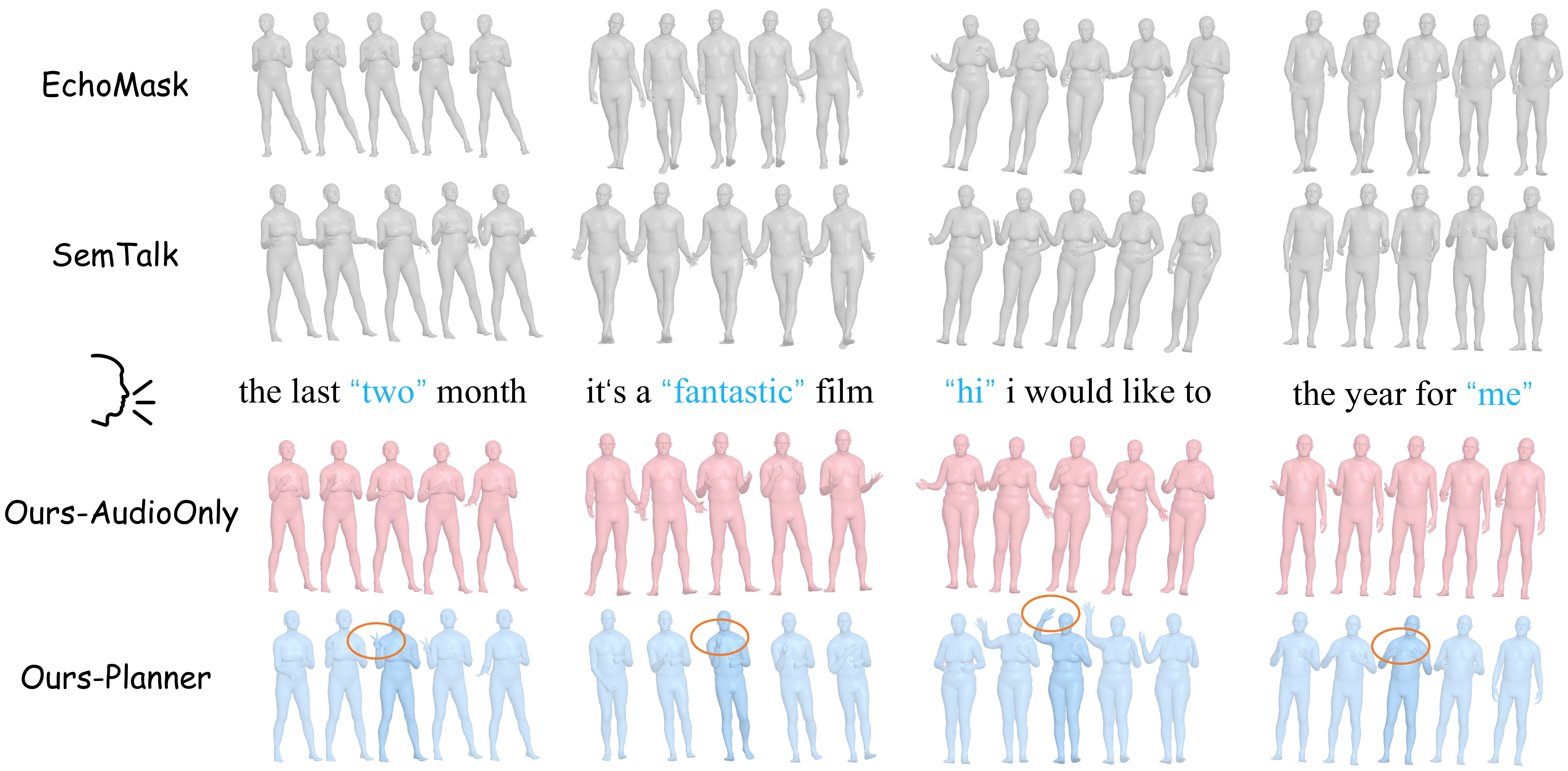}
\caption{\textbf{Generation on BEAT2.} Each column shows successive poses for the
    same speech. Blue text marks trigger words and orange circles highlight
    planner-conditioned gestures.}

\label{fig:qualitative}
\end{figure*}

\paragraph{Qualitative results.}
Each column of \FigRef{fig:qualitative} compares methods on the same speech.
The planned gestures make enumeration, approval, greeting, and self-reference
more explicit near their triggers. For example, near ``me,'' the speaker brings
a hand toward the chest. \FigureRef[(c)]{fig:grounding} gives further examples
of how different intents are realized through arm and hand configurations.

\paragraph{Motion around stroke peaks.}
On 48 events, VQ reference conditioning reduces FGD from 0.564 to 0.524
in the four seconds before the peak and from 0.582 to 0.568 in the four
seconds starting at the peak (\AppendixRef{app:local-context}).

\subsection{Ablation Studies}
\label{sec:ablation}

\begin{table*}[!ht]
\centering\small\setlength{\tabcolsep}{5pt}
\caption{\textbf{Planner comparison and VQ motion ablations.}
Planner variants share linguistic inputs and annotated triggers.
Motion variants share reference specifications and schedules.
Planner metrics are percentages. Details appear in \AppendixRef{app:planner-comparison}.}
\label{tab:ablation}
\normalcolor
\begin{tabular}{lrrrr}\toprule
\multicolumn{5}{l}{\textbf{(A) Planner adaptation}}\\
Planner&Intent $\uparrow$&Arm $\uparrow$&Joint form $\uparrow$&Compilable $\uparrow$\\\midrule
Qwen3-8B / schema&41.2&18.6&6&78\\
Form retrieval&--&26.3&--&--\\
Qwen3-8B / schema + retrieval&55&31&12&89\\
Gemini 2.5 Pro / schema + retrieval&65&37&16&93\\
GPT-5.6 / schema + retrieval&68&40&19&94\\
Qwen3-8B + LoRA&\textbf{71.5}&\textbf{43.8}&\textbf{22}&\textbf{96}\\\bottomrule
\end{tabular}
\par\smallskip
\normalcolor
\begin{tabular}{lrrr}\toprule
\multicolumn{4}{l}{\textbf{(B) Motion mechanisms (VQ)}}\\
Variant&Success (\%) $\uparrow$&Peak (ms) $\downarrow$&FGD $\downarrow$\\\midrule
Full&\textbf{44.2}&\textbf{140}&\textbf{0.571}\\
w/o $\mathcal L_{\mathrm{exec}}$&24.5&149&0.579\\
w/o phase conditioning&11.8&518&0.643\\
Anchor-agnostic remasking&29.7&176&0.689\\\bottomrule
\end{tabular}
\end{table*}

\paragraph{Planner adaptation.}
With annotated triggers fixed, LoRA raises Qwen3-8B's intent agreement
from 41.2\% to 71.5\% and arm agreement from 18.6\% to 43.8\%
(\TableRef[(A)]{tab:ablation}). Although 96\% of requests pass structural
checks, only 22\% match all seven geometric fields of the recorded form.
Several forms can express the same intent. These scores measure agreement
with a single reference given the trigger. The experiment does not measure trigger selection.

\paragraph{Execution supervision.}
Removing $\mathcal{L}_{\mathrm{exec}}$ reduces event success
from 44.2\% to 24.5\%, while peak error changes from 140 to
149\,ms and FGD from 0.571 to 0.579
(\TableRef[(B)]{tab:ablation}).
The larger adherence loss despite small timing and FGD changes
shows that distributional motion quality alone does not ensure
attribute execution.

\paragraph{Phase conditioning.}
This variant removes the infiller's $\phi$ and the decoder's
$\gamma$, while retaining anchor-centric remasking.
Event success drops to 11.8\%
and peak error rises to 518\,ms, supporting the contribution
of phase information in this architecture.
Success is measured at the requested frame without frame search,
so the comparison jointly evaluates form execution and temporal alignment.

\paragraph{Anchor-centric remasking.}
With the same anchors and update budget, anchor-agnostic remasking
reduces success from 44.2\% to 29.7\%, raises median absolute peak error
from 140 to 176\,ms and increases FGD from 0.571 to 0.689.
The FGD values in \TableRef[(B)]{tab:ablation} use a reference-event
subset distinct from the full generation test in \TableRef{tab:main}.

\section{Conclusion}
StrokeForm links a linguistic trigger to a requested gesture form at a
scheduled stroke peak. Fixed token addresses let a planner or a user
specify kinematic attributes while speech guides the surrounding motion.
On BEAT2, planning improves semantic matching but can increase FGD.
Rare attribute combinations limit coverage, and even supported requests
can fail to realize all attributes together. Explicit control over holds,
paths, speed, and multiple strokes remains open.

\subsection*{AI use statement}
GPT-5.6 proposed candidate triggers and intents for planner supervision.
We reviewed a sample of these annotations, checked trigger alignment and
geometric validity, and extracted form labels from recorded motion.
We also used large language models to help draft and edit text, prepare figures,
typeset the manuscript, and check references. We used AI-assisted scripts to
recompute the human evaluation point estimates in \TableRef{tab:main}
from participant responses. The authors take responsibility for the manuscript,
analyses, and conclusions.

\clearpage
\appendix

\setlength{\intextsep}{7pt plus 1pt minus 1pt}
\section{Model and Training Details}
\label{app:implementation}
\subsection{Grounded Motion Tokenizer and Flow Decoder}
\label{app:tokenizer-implementation}

\paragraph{Observed stroke peaks.}
We detect candidate intervals from body-relative wrist height and speed
at 30\,fps, low-pass filtered at 2 and 4\,Hz, respectively. Let $a_f$ be
the larger filtered wrist speed at frame $f$. In the first 75\% of each interval,
we find the first local peak $f_p$ reaching 55\% of the interval maximum,
falling back to the maximum. The observed stroke peak is the first subsequent
frame with $a_f<0.30a_{f_p}$. We discard intervals without this arrival.
At inference we schedule the peak from the trigger (\SectionRef{sec:planner}).

\paragraph{From fields to addresses.}
The arm key combines five per-side fields with two shared event fields.
The five fields are height (7 values), horizontal position (5), depth (5),
reach (5), and elbow flexion (4). The shared fields are handedness (3) and
bimanual relation (4). Palm orientation (20) and finger configuration (14)
supply the wrist and hand keys. Together these nine fields have 67 values.
\TableRef{tab:rvq-configuration} counts supported keys per partition.

We measure placement relative to the shoulder in units of rest shoulder width,
reach as a fraction of arm length, and palm orientation in the body frame.
We use only training data, including additional clips, to calibrate the
readouts, build vocabularies, and construct planner supervision. We freeze
the discretizers and address mapping before training. If any required key is
missing or unsupported, the event supplies no anchors or phase conditions.
Its motion remains available for free-motion training.

\begin{table}[!ht]
\centering\small
\caption{\textbf{Partition sizes and codebooks.} Counts are per copy.
Across eight partitions, the base level contains 148 stroke addresses and
2,432 free entries. RVQ adds five residual levels. All embeddings have 512 dimensions.}
\label{tab:rvq-configuration}
\begin{tabular*}{\linewidth}{@{\extracolsep{\fill}}lrrrrr@{}}\toprule
Partition & Copies & Joints & Stroke & Free & Per residual level \\\midrule
Arm & 2 & 3 & 48 & 384 & 256\\
Wrist & 2 & 1 & 16 & 128 & 256\\
Hand & 2 & 15 & 10 & 512 & 256\\
Trunk & 1 & 5 & 0 & 128 & 256\\
Lower body & 1 & 9 & 0 & 256 & 256\\\bottomrule
\end{tabular*}
\end{table}

\paragraph{Temporal encoding and decoding.}
Each encoder maps 120 frames of 6D rotations to 30 token positions.
Two stride-2 stages use kernel size 4, two residual blocks each, dropout
0.1, and widths $256\to512\to512$. Wrist rotations use body coordinates.
We concatenate the partition embeddings and repeat each token over four
frames. All partitions share an eight-block, width-512 flow decoder with
zero-initialized FiLM scale and shift heads.

\paragraph{Training objective.}
For $u\sim\mathcal U(0,1)$ and $\epsilon\sim\mathcal N(0,I)$, we pass
$\mathbf x_u=(1-u)\epsilon+u\mathbf x$ to the decoder in
Eq.~(\ref{eq:motion_decoder}) as $\mathbf x_{\mathrm{noisy}}$. The decoder
predicts clean motion $\hat{\mathbf x}$. Our losses are
\begin{align}
\mathcal L_{\mathrm{flow}} &=
\mathcal L_{\mathrm{rot}}+0.5\mathcal L_{\mathrm{vel}}
+0.25\mathcal L_{\mathrm{acc}}+0.1\mathcal L_{\mathrm{elbow}},\\
\mathcal L_{\mathrm{tok}} &=
\mathcal L_{\mathrm{flow}}+\mathcal L_{\mathrm{book}}
+0.25\mathcal L_{\mathrm{commit}}
+a(\mathcal L_{\mathrm{assign}}+2\mathcal L_{\mathrm{exec}}).
\end{align}
We set $a=0$ for anchor-free samples and $a=1$ otherwise.
Assignment uses cross-entropy over fixed addresses with temperature 4.
Execution uses $w(u)=1-u+0.1$ in Eq.~(\ref{eq:execution_loss}) and
evaluates all requested geometric fields on the same decoded frame.
Inference uses 20 Euler steps with velocity
$(\hat{\mathbf x}-\mathbf x_u)/(1-u)$ evaluated before $u=1$.

\paragraph{Residual quantization at stroke anchors.}
VQ uses the base level alone. RVQ uses the same base addresses and quantizes
residuals with $r^{(0)}=z$, $e^{(\ell)}=Q^{(\ell)}(r^{(\ell)})$ and
$r^{(\ell+1)}=r^{(\ell)}-e^{(\ell)}$.
Let $A_{n,p}=1$ if partition $p$ has a stroke anchor at token position $n$
and $0$ otherwise. The decoder receives
\begin{equation}
\hat z_{n,p}=e^{(0)}_{n,p}+(1-A_{n,p})\sum_{\ell=1}^{5}e^{(\ell)}_{n,p}.
\label{eq:rvq-anchor}
\end{equation}
Only the base embedding contributes at anchored positions. Uncontrolled
partitions at the same time retain all residual levels. We supervise assignment
at level zero and execution on the final decoded motion.

\clearpage
\subsection{Stroke-Anchored Generation}
\label{app:infiller-implementation}

\paragraph{Speech and motion tokens.}
We pool speech features to the token rate, giving 30 positions for a four-second
motion window. The Transformer has eight layers,
width 512, eight attention heads, feed-forward width 2048, dropout 0.1, and
separate free-code heads for each partition.

\paragraph{Phase at two time scales.}
Token phase combines an embedding of $\operatorname{clip}(n-n_a,-15,15)$,
normalized relative time, and event membership. At frame rate we divide
$t-t_a$ by $t_a-t_0$ before the peak and $t_1-t_a$ thereafter to obtain
$\tau_t$. In Eq.~(\ref{eq:phase_condition}), we set $s_{\mathrm{time}}=1\,\mathrm{s}$
and project four-frequency Fourier features to 128 dimensions.
Both phase signals are disabled outside retained events.

\paragraph{Masking and generation.}
We sample a training mask ratio $\cos(\pi r/2)$ with
$r\sim\mathcal U(0,1)$ and mask at least one free position. We exclude
anchors from prediction targets. For anchor-free samples we re-quantize
the motion using only free codebooks and disable phase conditioning.

During inference, round $r\in\{1,2,3,4\}$ leaves a fraction $\cos(\pi r/8)$
of the initial free positions masked. Each round updates the arms, trunk,
and lower body together, followed by wrists and then hands. In
Eq.~(\ref{eq:retention_score}), we set $w_{\mathrm{phase}}=0.6$ and
$w_{\mathrm{conf}}=0.4$. Confidence is the largest predicted probability.
For retained events $\mathcal E_{\mathrm{ret}}$, the phase score is
\begin{equation}
R_{\mathrm{phase},n}=\max_{m\in\mathcal E_{\mathrm{ret}}}
\left[1-\min\left(\frac{|n-n_{a,m}|}{15},1\right)\right].
\end{equation}
We remask the lowest scores and fill all remaining positions in the last
round. Audio-only generation uses confidence alone.

\paragraph{Residual prediction.}
After base infilling, the RVQ predictor generates levels 1 through 5
sequentially and time positions in parallel within each level. It conditions
on accumulated embeddings, speech, token phase, anchor membership, and a
level embedding. Weights are shared across levels with separate classification
heads per partition and level. We exclude anchors from residual sampling and loss computation, averaging
cross-entropy across valid positions and levels.

\subsection{Gesture Planner}
\label{app:planner-implementation}
Given local text, word times, and motion summaries, GPT-5.6 proposed a trigger and
one of 32 intents per candidate. Of 30,637 candidates, 14,902 had complete supported
keys and 14,772 passed semantic, geometric, and trigger checks. We retained
13,216 high-confidence examples (43.1\%). We apply LoRA (rank 16, $\alpha=32$,
dropout 0.05) to Qwen3-8B attention and MLP projections in non-thinking mode
with a 512-token limit.

\paragraph{Event compilation.}
We use greedy schema-constrained decoding. Event confidence is the minimum
over required fields of the geometric mean of each field's token probabilities.
User requests bypass this confidence filter. Both sources undergo the checks
in \SectionRef{sec:planner}. The form determines the token addresses and the
schedule determines their positions in time.

\subsection{Training Configuration}
\label{app:training}
After joint training we freeze the tokenizer and decoder and re-encode the training sequences for infilling. All modules use AdamW with warmup and cosine decay (\TableRef{tab:training}). Infiller training uses weight decay 0.01, gradient clipping at 1.0,
and bf16 precision.

\begin{table}[!ht]
\centering\small
\caption{\textbf{Optimization settings.} For the planner, Batch denotes the effective batch size.}
\label{tab:training}
\begin{tabular*}{\linewidth}{@{\extracolsep{\fill}}lrrrr@{}}\toprule
Module & Learning rate & Batch & Duration & Warmup \\\midrule
Tokenizer and decoder & $2\times10^{-4}$ & 128 & 20,000 steps & 1,000 steps \\
Masked infiller & $5\times10^{-5}$ & 128 & 6,000 steps & 300 steps \\
Planner (LoRA) & $2\times10^{-4}$ & 64 & 3 epochs & 3\% \\\bottomrule
\end{tabular*}
\end{table}

\clearpage
\section{Evaluation Protocols}
\label{app:evaluation}
\subsection{Cross-Method Human Evaluation}
\label{app:human-evaluation}
We compare GT and six generators
(\FigRef{fig:human_eval}, \TableRef{tab:sample-sizes}) following
\citet{nagy2025reliable} and \citet{nagy2026geneachallenge2026largescale}.
We omit check trials, unanswered trials, and participants who fail attention checks.
For 95\% intervals we bootstrap participants with all responses, holding stimuli fixed.

\begin{table}[!ht]
\centering\small
\caption{\textbf{Cross-method evaluation.} The final column counts judgments after quality control.}
\label{tab:sample-sizes}
\begin{tabular*}{\linewidth}{@{\extracolsep{\fill}}lrrrr@{}}\toprule
Task & Segments & Recruited & Retained & Valid judgments\\\midrule
Motion realism & 10 & 120 & 108 & 2,199\\
Speech alignment & 20 & 80 & 72 & 1,943\\
Semantic appropriateness & 20 & 80 & 72 & 1,955\\\bottomrule
\end{tabular*}
\end{table}

\paragraph{Realism.}
For ten complete utterances without severe tracking artifacts, viewers choose the
more human-like of two silent videos of the same utterance based on naturalness,
smoothness, and plausibility. Strong and weak preferences carry weights 2 and 1.
We fix GT at 1000 Elo.

\paragraph{Matching.}
Both tasks hold motion fixed. Viewers choose between the original audio and a
similar-duration clip from the same speaker. For muted clips with annotated events,
they choose between the transcript and a semantically different sentence of similar
length, both shown as timed subtitles. We fix distractors across methods and balance
positions. Matches ($+1$), mismatches ($-1$), and neutral responses ($0$) all enter the mean.

\subsection{Form Control}
\label{app:control-human}
\paragraph{Geometric execution.}
\TableRef{tab:execution} tests VQ on compilable events without planner prediction.
Success requires all seven geometric fields per active side
(\AppendixRef{app:tokenizer-implementation}) to match at $t_a$ without frame search.
The upper block scores against $\kappa$. The lower block holds speech and timing
fixed and scores original and edited outputs against $\kappa'$.

\paragraph{Perceptual evaluation.}
We test three events each for self-reference, leftward indication, evaluation,
and enumeration. Two requests per event and two realizations per request yield
144 videos and 72 pairs across three methods. Semantic Gesticulator~\citep{zhang2024semanticgesticulator}
uses a library reference per request, RAG-Gesture~\citep{mughal2025raggesture}
a training example via inversion and guidance, and StrokeForm-RVQ a compiled form.
For \FigRef{fig:form-control-comparison} we mirror and re-encode the leftward Semantic
Gesticulator reference and interpolate RAG-Gesture from 15 to 30\,fps for display.

Each of 20 viewers judged 18 edit pairs and rated 36 videos for following and
36 silent videos for naturalness on 1--5 scales. Five judgments per item yield
240 ratings per scale and 120 edit judgments per method. For RVQ, 88\% of edit
judgments indicated success on both the requested change and preservation of
specified attributes (\TableRef{tab:control-human}).

\subsection{Conditional Planning}
\label{app:planner-comparison}
\TableRef[(A)]{tab:ablation} fixes annotated triggers, context, and schema.
Examples come from training data. We score intent against the annotation
and average arm agreement over five geometric fields. Joint agreement requires
all seven fields on all active sides. We check timing, completeness, and
support before confidence filtering. Missing or invalid predictions count as failures.

\subsection{Motion Around Reference Peaks}
\label{app:local-context}
We select 24 two-event clips independently of quality or execution success.
For the 48 reference peaks, we pool GT and generated features separately over
complete windows $[t_a-4\,\mathrm{s},t_a)$ and $[t_a,t_a+4\,\mathrm{s})$.
Adding reference forms and timing to audio reduces RVQ FGD from 0.377 to
0.352 before the peak and from 0.392 to 0.383 after it.

\end{document}